\pdfoutput=1
\documentclass{article}
\usepackage{spconf,amsmath,graphicx,hyperref}

\usepackage{amssymb,booktabs}
\usepackage[T1]{fontenc}
\usepackage{enumitem}
\usepackage[expansion=false]{microtype}
\hypersetup{colorlinks=true,urlcolor=blue,citecolor=black,linkcolor=black}
\newcommand{\wavlmurl}{https://github.com/microsoft/UniSpeech/tree/main/downstreams/speaker_verification}
\newcommand{\ecapaurl}{https://huggingface.co/speechbrain/spkrec-ecapa-voxceleb}
\newcommand{\loss}[1]{L_{\mathrm{#1}}}
\newcommand{\PX}{P_{\mathrm{X}}}
\newcommand{\PS}{P_{\mathrm{S}}}
\newcommand{\HX}{H_{\mathrm{X}}}
\newcommand{\HS}{H_{\mathrm{S}}}

\title{Cross-Lingual Voice-Preservation Evaluation\\ in Speech-to-Speech Translation}
\name{\shortstack{\itshape Wenrui Liang\textsuperscript{1}, Yuxiang Zhao\textsuperscript{2,3}, Zhiyun Fan\textsuperscript{1}, Yu Pu\textsuperscript{1},\\\itshape Baiji Liu\textsuperscript{1}, Tianhong Zhou\textsuperscript{1}, Zhifu Gao\textsuperscript{1,*}, Xiangang Li\textsuperscript{1,*}}%
\thanks{\textsuperscript{*}Corresponding authors: Zhifu Gao and Xiangang Li.}}
\address{{\small\textsuperscript{1}Alibaba Token Foundry, Alibaba Group\quad\textsuperscript{2}Shanghai Jiao Tong University\quad\textsuperscript{3}Shanghai Innovation Institute}\\
{\small\ttfamily\href{mailto:lwr24@mails.tsinghua.edu.cn}{lwr24@mails.tsinghua.edu.cn},
\{\href{mailto:zhifu.gzf@alibaba-inc.com}{zhifu.gzf}, \href{mailto:lixiangang.lxg@alibaba-inc.com}{lixiangang.lxg}\}@alibaba-inc.com}}
\begin{document}
\ninept
\maketitle
\begin{abstract}
Evaluating voice preservation in speech-to-speech translation is challenging because language mismatch can distort speaker similarity and reverse output rankings. Target-language references can reduce this mismatch but may be difficult to obtain in practice. To address this issue, we adapt a WavLM baseline model for more reliable cross-lingual voice-preservation evaluation. Specifically, our two-stage framework first performs bilingual identity adaptation to improve cross-lingual speaker representation, and then distills ranking preferences derived from target-language references into source-reference scoring, while retaining language regularization throughout training. We further introduce PairAcc to evaluate model performance. On the Mandarin--English EMIME dataset, the adapted WavLM evaluator achieves 78.53\% Human PairAcc and 75.26\% Proxy PairAcc, improving human agreement by 6.78 percentage points over the WavLM baseline. We have released model checkpoints for use in voice-preservation evaluation at \url{https://github.com/QwenAudio/FunResearch/tree/main/S2ST-VoiceEval}.
\end{abstract}
\section{Introduction}
\label{sec:intro}
Voice-preserving speech-to-speech translation (S2ST) aims to retain the source speaker's voice while translating speech content~\cite{ref1,ref2}. Recent benchmarks therefore evaluate not only semantic fidelity but also speaker similarity~\cite{ref3,ref4}. Given two translations of the same input, evaluation should determine which output sounds more like the source speaker, commonly by comparing speaker-embedding cosine similarities~\cite{ref3}.

\begin{figure}[t]
\centering
\includegraphics[width=\columnwidth]{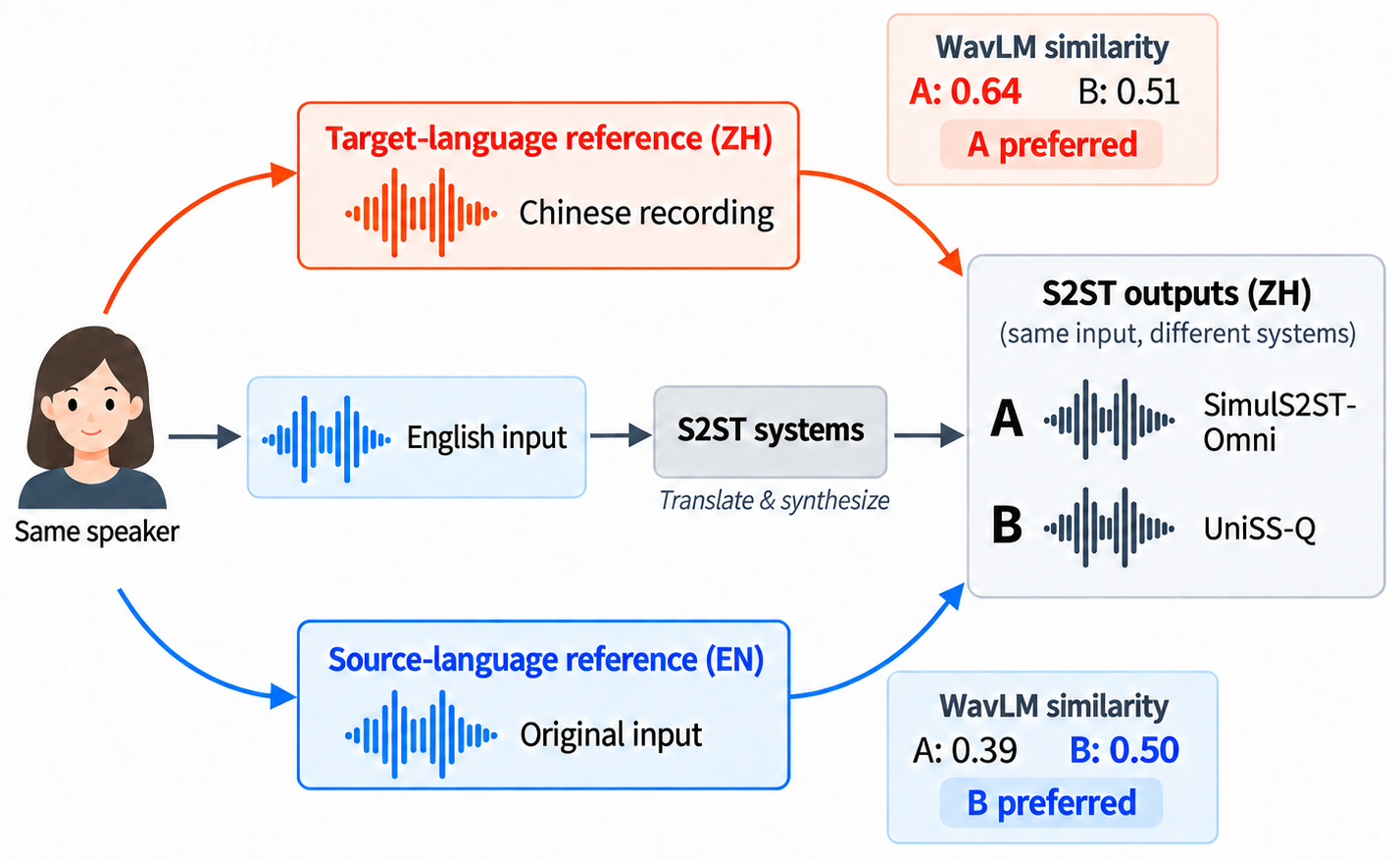}
\caption{WavLM reverses its preference between two fixed Chinese outputs when the reference changes from Chinese to English. Both references belong to the same speaker but differ in language.}
\label{fig:reversal}
\end{figure}

This evaluation is inherently cross-lingual: the source reference and translated outputs are spoken in different languages~\cite{ref5}. Speaker encoders are known to be language-sensitive~\cite{ref6,ref7}, with cross-language score shifts~\cite{ref8}, but a uniform score shift would not necessarily affect system comparison because candidate order is preserved. The more consequential failure is \textit{ranking instability}: reference changes affect candidates non-uniformly and may reverse their relative order. As illustrated in Fig.~\ref{fig:reversal}, changing the reference from Chinese to English reverses WavLM's preference between two fixed Chinese outputs. On our evaluation set, WavLM reverses 22.09\% of pairwise preferences when switching between source and target references.

Target-language references avoid cross-language comparison and are used by recent benchmarks such as OpenSTBench~\cite{ref3}, but they may be unavailable for new speakers, whereas the source recording is always available in S2ST. Existing cross-lingual speaker verification methods address language variation through score normalization or adversarial adaptation~\cite{ref7,ref9,ref10}; however, better speaker verification does not necessarily imply better ranking of generated voices~\cite{ref11,ref12,ref13}. Perceptual similarity evaluators instead learn from human similarity ratings~\cite{ref14,ref15,ref16}, which are costly to collect at scale.

We therefore learn a source-reference evaluator by transferring rankings from a frozen WavLM teacher that scores candidates against target-language references. Our two-stage framework first performs \textit{bilingual identity adaptation} (BIA) on real cross-language recordings using supervised contrastive learning and similarity preservation, and then applies \textit{target-reference ranking distillation} on generated outputs. \textit{Alternating language adaptation} (ALA) further regularizes language information. At inference, only the source reference and candidate outputs are required. We evaluate ranking agreement against ECAPA-based proxy labels and human pairwise preferences.

Our contributions are fourfold:
\begin{itemize}[nosep,leftmargin=1em,beginpenalty=100,midpenalty=0]\interlinepenalty=10000
\item We characterize reference-dependent ranking instability in voice-preserving S2ST and establish proxy and human evaluation protocols for source-reference ranking.
\item We propose a two-stage evaluator combining bilingual identity adaptation, target-reference ranking distillation, and language regularization, requiring only source references at inference.
\item Experiments on Mandarin--English EMIME show improved ranking stability and agreement with both proxy and human preferences over the WavLM baseline.
\item We release our trained models and inference scripts for cross-lingual voice-preservation evaluation.
\end{itemize}

\section{Method}
\label{sec:method}
\begin{figure*}[t]
\centering
\includegraphics[width=\textwidth]{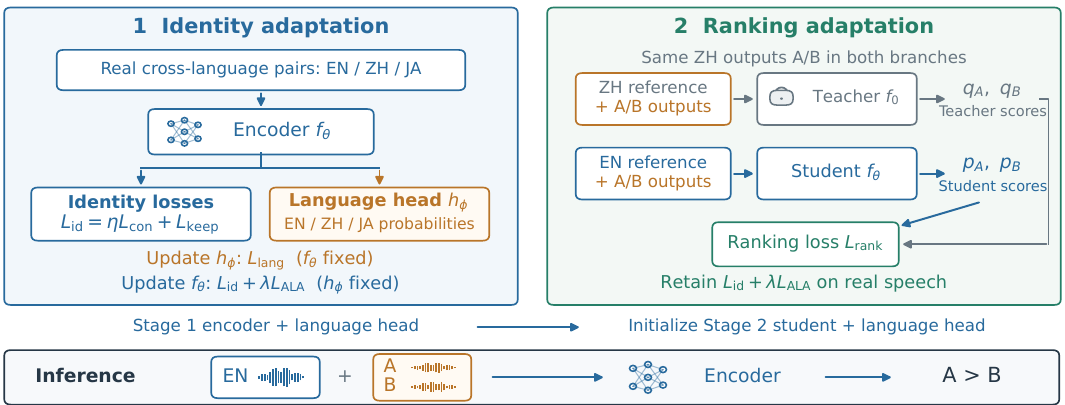}
\caption{Two-stage training and source-reference inference (EN$\rightarrow$ZH illustrated). EN/ZH reference recordings share a speaker; A/B denote candidate outputs. The lock marks the frozen WavLM teacher.}
\label{fig:training}
\end{figure*}

Figure~\ref{fig:training} summarizes training. Stage~1 learns from real cross-language pairs; its encoder and language classifier initialize Stage~2, which adds generated-speech ranking distillation while retaining the identity and language objectives. The teacher remains frozen.

\subsection{Teacher--student scoring}\label{sec:scoring}
For input $i$, $s_i$ is the source recording, $g_{ik}$ system $k$'s output, and $t_i$ a target-language recording of the same speaker. We rank outputs by voice preservation, separately from translation correctness and naturalness. For fixed encoder $f$, define $c_f(r,g)=\cos(f(r),f(g))$ and gap $d_{ikl}(r)=c_f(r,g_{ik})-c_f(r,g_{il})$. A reversal occurs when $d_{ikl}(s_i)d_{ikl}(t_i)<0$. We switch only reference recordings, keeping the evaluator, candidates and labels fixed.

During training, both references are available. Before adaptation, student encoder $f_\theta$ and frozen teacher $f_0$ share \href{\wavlmurl}{Microsoft's WavLM-Large speaker checkpoint}~\cite{ref17}. Their same-language teacher and cross-language student scores are
\begin{equation}
q_{ik}=\cos(f_0(t_i),f_0(g_{ik})),\quad
p_{ik}=\cos(f_\theta(s_i),f_\theta(g_{ik})).
\end{equation}
Here, $\cos(\cdot,\cdot)$ is cosine similarity; higher scores indicate greater model-estimated speaker similarity.

\subsection{Identity adaptation}
\noindent\textbf{Speaker identity supervision.} Supervised contrastive loss $\loss{con}$ \cite{ref18} uses same-speaker positives and different-speaker negatives regardless of language. Inspired by similarity-preserving distillation~\cite{ref19}, the similarity-preservation loss $\loss{keep}$ retains the frozen teacher's pairwise cosine similarities. We group same-language real-speech recording pairs within each batch by same or different speaker identity, excluding self-pairs. The mean squared errors (MSE) between student and teacher cosines are $\mathrm{MSE}_{+}$ and $\mathrm{MSE}_{-}$ for these groups, respectively. Each group pools languages; empty groups contribute zero. Both stages use
\begin{equation}
\loss{id}=\eta\loss{con}+
\underbrace{\tfrac{1}{2}(\mathrm{MSE}_{+}+\mathrm{MSE}_{-})}_{\loss{keep}}.
\end{equation}

\textbf{Language regularization.} Alternating language adaptation (ALA) follows the domain-confusion approach in~\cite{ref20}. Classifier $h_\phi$ predicts a language label from $C=3$ possible languages for recording $x$, whose true label is $\ell$. \textbf{Classifier update.} Fix $\theta$ and minimize $\loss{lang}$ over $\phi$. \textbf{Encoder update.} Fix $\phi$ and minimize $\loss{ALA}$ alongside the identity losses:
\begin{equation}
\begin{aligned}
\loss{lang}&=-\mathbb{E}_{x,\ell}\log h_\phi(f_\theta(x))_\ell,\\
\loss{ALA}&=-\mathbb{E}_x\,\frac{1}{C}\sum_{c=1}^C\log h_\phi(f_\theta(x))_c .
\end{aligned}
\end{equation}
With $\phi$ fixed, gradients pass through its computation to the encoder.

Including language regularization gives the encoder objective
\begin{equation}
\loss{adapt}=\loss{id}+\lambda\loss{ALA}.
\end{equation}
Stage~1 alternates classifier and encoder update blocks. BIA uses $\lambda=0$; BIA+ALA enables language regularization. The suffix +Rank denotes Stage~2 continuation. The complete model retains ALA in both stages.

\subsection{Target-reference ranking distillation}
Ranking distillation transfers teacher rankings~\cite{ref21}. Our Stage~2 uses WavLM teacher targets $y^{\mathrm{T}}_{ikl}=\operatorname{sign}(\Delta q_{ikl})$, where $\Delta q_{ikl}=q_{ik}-q_{il}$. The active set $\mathcal{A}$ retains comparisons with $|\Delta q_{ikl}|>\delta$ to exclude near ties. The student minimizes
\begin{equation}
\loss{rank}=\underset{(i,k,l)\in\mathcal{A}}{\operatorname{mean}}
\left[m-y^{\mathrm{T}}_{ikl}(p_{ik}-p_{il})\right]_+,
\end{equation}
where $[x]_+=\max(0,x)$ and $m>0$ is the required student margin; an empty active set contributes zero. We retain the adaptation objective in Stage~2:
\begin{equation}\label{eq:total}
L=\alpha\loss{rank}+\loss{adapt}.
\end{equation}
Each iteration performs one classifier update followed by one encoder update: minimize $\loss{lang}$ over $\phi$ using detached real-speech embeddings, then fix $\phi$ and minimize Eq.~\eqref{eq:total} over $\theta$. Inference uses only the student, source reference and candidate outputs.

\section{Evaluation and experimental setup}
\subsection{Training data}
For identity and language supervision, we use an internal real-speech corpus of approximately 100 hours from 1,413 speakers, with same-speaker recordings paired across all three language combinations among Mandarin Chinese (ZH), English (EN) and Japanese (JA). Its Mandarin--English subset contains 33.3 hours from 599 bilingual speakers. We use these recordings as source inputs and same-speaker target-language references, generating UniSS-Q and SimulS2ST-Omni (Omni) outputs for distillation. All variants share the training data.

\subsection{Test data}
Our test sets are based on EMIME, a public Mandarin--English corpus of parallel speech recorded by bilingual speakers reading translated sentences~\cite{ref22}. Recordings from 14 speakers provide source utterances $s_i$ and paired target-language references $t_i$ from the same speaker in both translation directions. We generate S2ST outputs from these inputs to construct the proxy and human evaluation sets below. EMIME is excluded from training.

\textbf{Proxy evaluation set.} For each input, we compare all pairs of outputs from UniSS-Q~\cite{ref23}, SimulS2ST-Omni~\cite{ref24}, offline X-Translator~\cite{ref25}, and CosyVoice~\cite{ref26}. The set contains 7,056 comparisons across both translation directions. CosyVoice shares X-Translator's translated text and source prompt; the other systems use their native generation paths. Labels are supplied by frozen \href{\ecapaurl}{SpeechBrain ECAPA-TDNN}~\cite{ref27,ref28}, which is excluded from evaluator comparisons.

\textbf{Human evaluation set.} The human evaluation set contains 177 comparisons of UniSS-Q or UniSS-P against Omni for the EMIME speakers; P is another UniSS variant~\cite{ref23}. Each comparison has one human voice-similarity judgment. We retain judgments consistent with same-language ECAPA preferences.

\subsection{Evaluation metrics}
Each sample compares two systems' outputs $g_{ik}$ and $g_{il}$ for the same input $s_i$ (Section~\ref{sec:scoring}). The evaluator selects the output with higher embedding cosine similarity to $s_i$ (cross-language) or $t_i$ (same-language).

We expect same-language similarity judgments to be more reliable because the reference and generated outputs have no language mismatch. We therefore use frozen ECAPA's choices with reference $t_i$ as proxy labels. Human labels are obtained through cross-language listening: listeners hear $s_i$ and both outputs, then select the output that better preserves the source speaker's voice. Evaluation labels remain fixed when the evaluator or reference condition changes.

For $N$ samples pooled across both translation directions, let $\hat y_n$ denote the candidate selected by the evaluator for sample $n$, and $y_n$ the candidate preferred according to the proxy or human label. PairAcc is
\begin{equation}
\mathrm{PairAcc}=\frac{100}{N}\sum_{n=1}^N \mathbf{1}[\hat y_n=y_n].
\end{equation}
PairAcc is the percentage of comparisons agreeing with the labels. Cross-/same-language Proxy PairAcc is denoted by $\PX$/$\PS$, and Human PairAcc by $\HX$/$\HS$. Both human metrics use the same 177 comparisons and source-reference judgments; only the evaluator's reference changes between $s_i$ and $t_i$.

\textbf{Ranking stability.} For each evaluator, the reversal rate is the percentage of all 7,056 candidate pairs satisfying $d_{ikl}(s_i)d_{ikl}(t_i)<0$, without label-based screening. We compute Spearman's $\rho$ between source- and target-reference rankings of the four candidates for each input, then average over 1,176 inputs.

\textbf{Auxiliary metrics.} On real EMIME speech, equal error rate (EER) is the rate at which false acceptance and false rejection rates are equal; lower is better. We use all unique cross-language recording pairs with the same speaker as positives and different speakers of the same gender as negatives. Speaker similarity (SpkSim) is the mean cosine similarity over unique same-speaker pairs, computed separately within and across languages. Both metrics exclude self-pairs.

\subsection{Training settings}
We fine-tune the top twelve WavLM layers, speaker backend and layer fusion in both stages. We use $m=0.02$, $\delta=0.01$, $\eta=0.1$, $\lambda=0.01$ and $\alpha=0.25$. Stage~1 comprises 5,000 updates arranged in alternating classifier and encoder blocks: 4,400 classifier updates and 600 encoder updates. The ranking stage performs 1,000 iterations, each with one classifier update followed by one encoder update. We report the final checkpoint of each prescribed stage.

\subsection{Baselines}
We evaluate released automatic speaker verification (ASV) models as S2ST voice-preservation evaluators, including two systems adapted for cross-language ASV in the TidyVoice 2026 Challenge.

\textbf{x-vector.} We use SpeechBrain's VoxCeleb-trained x-vector as a standard ASV baseline~\cite{ref28,ref29}.

\textbf{WavLM.} We use the teacher's pretrained WavLM-Large checkpoint~\cite{ref17} as the ASV baseline.

\textbf{SimAM-ResNet34.} The official TidyVoice challenge baseline is pretrained on VoxBlink2 and VoxCeleb2, then fine-tuned on TidyVoiceX using large-margin training for cross-language ASV~\cite{ref30}.

\textbf{TidyVoice GRL.} This participant system uses w2v-BERT 2.0 with layer adapters and multi-scale feature aggregation. Language-adversarial training with a gradient reversal layer (GRL) promotes language-invariant speaker embeddings for multilingual ASV~\cite{ref10}.

\section{Experimental results}
\subsection{Accuracy and ranking stability}
\begin{table}[t]
\centering
\caption{Main results (\%). $\PX$/$\PS$: cross-/same-language ECAPA Proxy PairAcc; $\HX$/$\HS$: Human PairAcc. Ours is the complete BIA+ALA+Rank model with language regularization in both stages.}
\label{tab:main}
\setlength{\tabcolsep}{2.5pt}
\begin{tabular}{lrrrrr}
\toprule
Evaluator & $\PX$ & $\PS$ & $\HX$ & $\HS$ & EER\\
\midrule
x-vector & 65.26 & 70.14 & 68.36 & \textbf{79.10} & 9.63\\
SimAM-ResNet34 & 67.66 & 73.06 & 73.45 & 76.27 & 4.63\\
TidyVoice GRL & 73.64 & 75.31 & 69.49 & 72.32 & \textbf{0.40}\\
WavLM (baseline) & 71.44 & \textbf{76.05} & 71.75 & 77.40 & 7.78\\
\midrule
Ours & \textbf{75.26} & 75.98 & \textbf{78.53} & 78.53 & 1.49\\
\bottomrule
\end{tabular}
\end{table}
\noindent\textbf{Source-reference accuracy.} Ours leads Table~\ref{tab:main} in $\PX$ and $\HX$ at 75.26\% and 78.53\%, improving over the WavLM baseline by 3.81 and 6.78 percentage points (pp). Using source references, it also exceeds target-reference WavLM's agreement with the same human labels: 77.40\%. These gains support source-reference evaluation for speakers without target-language recordings.

\textbf{Ranking stability.} WavLM reverses 1,559/7,056 pairwise preferences (22.09\%), with mean within-input Spearman $\rho=0.636$. Ours yields 1,251 reversals (17.73\%) and $\rho=0.723$. The 19.8\% relative reduction in reversals, together with higher Spearman correlation, indicates more consistent candidate ordering across reference conditions.

\textbf{Verification versus perception.} Ours reduces EER from 7.78\% to 1.49\%. TidyVoice GRL has the lowest EER (0.40\%) but lower $\HX$ (69.49\%) than WavLM (71.75\%) and Ours (78.53\%). Thus, the best verification model among these evaluators does not achieve the highest agreement with generated-voice preferences.

\subsection{Loss ablations and ranking adaptation}
Table~\ref{tab:ablation} reports ablations of each BIA+ALA objective under shared initialization, data and training settings, followed by ranking adaptation of BIA and BIA+ALA. These two variants each continue from their own Stage~1 checkpoint with their retained objectives for 1,000 encoder updates.

\begin{table}[b]
\centering
\caption{Loss ablations (\%). $\loss{con}$, $\loss{keep}$ and $\loss{ALA}$: contrastive, similarity-preservation and language-regularization losses; $\checkmark$ / --: enabled/removed from the encoder objective. Ours denotes BIA+ALA+Rank. Best values per column are bold.}
\label{tab:ablation}
\setlength{\tabcolsep}{1.5pt}
\begin{tabular}{@{}lcccrrrrr@{}}
\toprule
Variant & $\loss{con}$ & $\loss{keep}$ & $\loss{ALA}$ & $\PX\uparrow$ & $\PS\uparrow$ & $\HX\uparrow$ & $\HS\uparrow$ & EER$\downarrow$\\
\midrule
\multicolumn{9}{l}{\textit{Stage 1}}\\
w/o $\loss{keep}$ & $\checkmark$ & -- & $\checkmark$ & 74.49 & 75.11 & 76.27 & 76.27 & 2.18\\
w/o $\loss{con}$ & -- & $\checkmark$ & $\checkmark$ & 73.67 & 75.68 & 74.58 & 76.84 & 5.60\\
BIA & $\checkmark$ & $\checkmark$ & -- & 74.90 & 75.61 & 77.97 & 78.53 & 1.60\\
BIA+ALA & $\checkmark$ & $\checkmark$ & $\checkmark$ & 74.79 & 75.50 & 77.97 & 77.97 & 1.62\\
\midrule
\multicolumn{9}{l}{\textit{Stage 2: adding ranking}}\\
BIA+Rank & $\checkmark$ & $\checkmark$ & -- & 75.11 & \textbf{76.39} & 76.27 & \textbf{79.10} & 1.52\\
Ours & $\checkmark$ & $\checkmark$ & $\checkmark$ & \textbf{75.26} & 75.98 & \textbf{78.53} & 78.53 & \textbf{1.49}\\
\bottomrule
\end{tabular}
\end{table}

\textbf{Identity adaptation gains.} Using only $\loss{con}$ and $\loss{keep}$, BIA raises $\PX$ from 71.44\% to 74.90\% and $\HX$ from 71.75\% to 77.97\%.

Removing $\loss{con}$ lowers $\HX$ from 77.97\% to 74.58\% and raises EER from 1.62\% to 5.60\%; removing $\loss{keep}$ yields 76.27\% and 2.18\%, respectively. These effects are consistent with complementary roles: contrastive supervision connects identities across languages, while $\loss{keep}$ preserves graded similarities useful for comparing voices.

\textbf{ALA in Stage 1.} Removing ALA preserves $\HX$ at 77.97\% and slightly improves the other metrics.

\begin{figure}[t]
\centering
\includegraphics[width=\columnwidth]{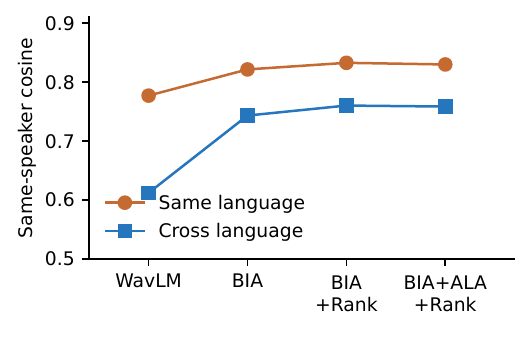}
\caption{Mean same-speaker cosine within and across languages on real EMIME speech for the fixed evaluators.}
\label{fig:cosine}
\end{figure}

Figure~\ref{fig:cosine} provides a representation diagnostic: BIA raises cross-language same-speaker cosine from 0.612 to 0.743 and narrows the same-/cross-language gap from 0.165 to 0.078.

\textbf{Ranking adaptation gains.} Teacher rankings supply supervision on generated speech beyond real-speech identity labels. With ALA retained, Stage~2 improves all five metrics: $\PX$ reaches 75.26\% and $\HX$ rises from 77.97\% to 78.53\%. Without ALA, $\PX$ improves to 75.11\%, but $\HX$ falls to 76.27\%.

\textbf{ALA across stages.} Retaining ALA raises final $\HX$ by 2.26 pp and improves $\PX$ and EER, while lowering $\PS$ (76.39\% to 75.98\%) and $\HS$ (79.10\% to 78.53\%).

\subsection{Two-stage versus joint training}
\begin{table}[ht]
\centering
\caption{Training strategies (\%). Joint uses all losses from initialization; Ours adds ranking after identity adaptation. Best metrics are bold.}
\label{tab:joint}
\setlength{\tabcolsep}{2.6pt}
\begin{tabular}{lrrrrr}
\toprule
Variant & $\PX\uparrow$ & $\PS\uparrow$ & $\HX\uparrow$ & $\HS\uparrow$ & EER$\downarrow$\\
\midrule
Joint & 74.49 & 75.69 & 76.27 & 76.84 & 2.42\\
Ours & \textbf{75.26} & \textbf{75.98} & \textbf{78.53} & \textbf{78.53} & \textbf{1.49}\\
\bottomrule
\end{tabular}
\end{table}

Under equal encoder update budgets and loss weights (Table~\ref{tab:joint}), Ours improves all five metrics: $\PX$ rises from 74.49\% to 75.26\%, $\HX$ gains 2.26 pp, and EER falls from 2.42\% to 1.49\%. These results favor establishing cross-language identity representations before introducing generated-speech ranking supervision.

\section{Conclusion}
We address reference-language distortions in speaker similarity and candidate rankings for S2ST voice-preservation evaluation by adapting WavLM through cross-lingual identity learning and target-reference ranking distillation, improving evaluation with source-language references. Experiments on EMIME show that the complete model achieves 75.26\% Proxy PairAcc and 78.53\% Human PairAcc while substantially reducing ranking reversals. Ablations support the complementary roles of identity adaptation, language regularization, and ranking distillation. We have also open-sourced the trained evaluator to support future research on S2ST voice-preservation evaluation.

\clearpage
\bibliographystyle{IEEEbib}
\bibliography{refs}

\end{document}